\documentclass[9pt,twocolumn,twoside]{opticajnl}
\journal{opticajournal} % use for journal or Optica Open submissions

\setboolean{shortarticle}{true}
\usepackage{lineno}
\usepackage{upgreek}

\title{High-energy fiber-delivered ultrashort pulses on demand}
\author[1]{Zachary H. Withers}
\author[1]{Michael J. Wahl}
\author[1]{Adam Jenkins}
\author[1]{Nai-Yu Tsai}
\author[2]{Nicholas Teoh}
\author[1]{Yuanchi Qing}
\author[1]{Myles Silfies}
\author[1,2,*]{Thomas K. Allison}

\affil[1]{Department of Physics and Astronomy, Stony Brook University, Stony Brook, New York 11794-3800, USA}
\affil[2]{Department of Chemistry, Stony Brook University, Stony Brook, New York 11794-3400, USA}

\affil[*]{thomas.allison@stonybrook.edu}

\begin{abstract}
  
  Nonlinear fiber amplifiers can deliver high-energy ultrashort pulses in all-fiber configurations and with bandwidth beyond conventional gain-narrowing limits.
  However, they are in general finely tuned to operate with only a narrow range of seed parameters.
  We describe a polarization modulation method for operating nonlinear fiber amplifiers with arbitrary pulse patterning. We demonstrate this scheme on a highly nonlinear erbium-doped fiber amplifier delivering 44 fs pulses at 1550 nm with greater than 100 kW peak power.
  We also demonstrate the generation of high-contrast arbitrary pulse trains at 1030 nm and 780 nm from this system, ideal for seeding Yb- and Ti:Sapphire-based amplifiers, respectively.

\end{abstract}

\setboolean{displaycopyright}{false} % Do not include copyright or licensing information in submission.

\begin{document}

\maketitle

Amplified ultrashort-pulse fiber lasers are now widely-used tools in both research and industrial settings.
Some applications use the output of an all-fiber laser system directly, and some use fiber lasers as a robust front end for seeding solid-state amplifier systems with larger mode area and higher output pulse energy.
In general, one of the main challenges in the design of ultrashort-pulse fiber laser systems is the management of nonlinear phase shifts accumulated by traversing long medium lengths with small mode area.
Designers of ultrafast ﬁber amplifiers usually then take one of two approaches: embrace nonlinearity or use chirped-pulse amplification (CPA), sometimes with very large stretcher and compressor modules \cite{Ruehl_OptLett2010,Eidam_OptLett2010}, to avoid it.
The latter approach of linear CPA has the advantage of somewhat more flexibility in design, and less fine-tuning required in construction, since the amplifier performance does not depend sensitively on fiber lengths, pump power, or the input pulse parameters.
However, the nonlinear fiber amplifier approach can have distinct advantages, including a robust all-fiber design and substantially shorter output pulses since the output bandwidth is not limited by the amplifier gain narrowing \cite{Fermann_PRL2000,Xing_APLPhotonics2021,Chong_RepProgPhys2015}.
For example, high-power nonlinear Yb:fiber amplifiers based on the similariton/parabolic amplifier approach can achieve sub-50 fs pulse durations without subsequent nonlinear broadening and compression \cite{Zhao_OptExp2014}, whereas linear CPA Yb:fiber systems are typically limited to 150 fs pulses or longer \cite{Li_RSI2016}.

Nonlinear erbium-doped fiber amplifiers (EDFA) operating at 1550 nm, pioneered by Leitenstorfer and co-workers \cite{tauser_amplified_2003, tauser_widely_2004,brida_ultrabroadband_2014}, have become a particular success story, and find increasingly more applications.
By carefully controlling the input spectrum/phase, amplifier gain, and fiber lengths, one can achieve sub-50 fs pulses with greater than 100 kW peak power directly at the output of standard single-mode fibers with no free-space optics \cite{Ycas_Thesis2013,Ycas_OptLett2012}.
Subsequently launching these pulses into short anomalous-dispersion highly-nonlinear fibers (HNLF) can produce tunable and broadband frequency combs covering 0.8 to 2 $\upmu$m \cite{brida_ultrabroadband_2014},
and this scheme now routinely used to seed both Yb:fiber and Tm:fiber systems operating at 1 $\upmu$m \cite{Maser_ApplPhysB2017,Catanese_OptLett2020} and 2 $\upmu$m \cite{Hettel_OptExp2024}, respectively.
With normal-dispersion HNLF, one can generate few-cycle pulses useful for producing broadband frequency combs in the mid-IR and THz via intra-pulse difference frequency generation.
This nonlinear EDFA/HNLF technology has opened many new areas of research, including dual-comb spectroscopy in the molecular fingerprint regime \cite{Timmers_Optica2018} and field-resolved mid-IR spectroscopy \cite{Sell_APL2008, Kowligy_SciAdv2019}.

\begin{figure*}[t]
  \centering
  \includegraphics[width = \linewidth]{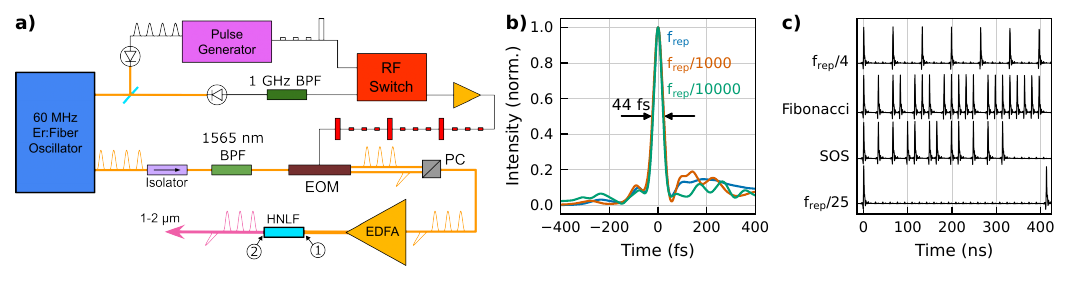}
  \caption{\fontsize{8}{10}\selectfont
  (a) Experimental setup depicting a 25\% duty cycle. 
  Pulses from an Er:fiber oscillator are selectively routed to either the fast or slow axis of a nonlinear fiber amplifier (EDFA) using a 1x2 Mach-Zender interferometer (EOM) and a polarization combiner (PC). 
  The EOM is driven by RF pulses with 1 GHz carrier frequency (red) derived from the oscillator pulse train.
  (b) Second harmonic frequency resolved optical gating (SHG-FROG) reconstructions of selected pulses at the end of the compression fiber shows that the output pulse shape is independent of the EOM's duty cycle.
  (c) Oscilloscope traces showing example sequences written into the pulses. The pulse contrast immediately after the EDFA is 15 dB.}
  \label{fig:diagram}
\end{figure*} 

An outstanding challenge in the design of nonlinear fiber amplifiers is facile modulation of the pulse repetition rate or pulse pattern.
It is in general much easier to do pulse picking \emph{before} an amplifier due to the lower pulse energies, and this is routinely done in linear CPA systems which can be designed to work with variable repetition rate.
However, the fine balance at play in a nonlinear fiber amplifier generally only works in a very narrow range of seed and amplifier parameters. 
Once optimized for a particular repetition rate, increasing dead time between pulses allows for more gain buildup, and thus a change in the individual pulse energy \cite{brida_ultrabroadband_2014}, upsetting the balance between nonlinearity and dispersion that leads to compressed output pulses.
This complication inhibits the use of nonlinear fiber amplifier systems in both scientific and industrial applications where variable repetition rate or burst mode pulse patterning are required, such as laser machining \cite{Forster_Materials2021}.    

In this letter, we introduce a method for producing ultrashort pulses from nonlinear fiber amplifiers with arbitrary pulse patterning.
The key idea is to keep the operating repetition rate of the nonlinear fiber amplifier fixed, but modulate the polarization of the seed pulses.
This keeps the pulse energy, gain dynamics, and nonlinear phase shifts of the system nominally independent of the programmed seed pulse pattern.
Selection of the desired pulses is then simply achieved using a polarizer at the output of the fiber amplifier.
We demonstrate this scheme on a highly-nonlinear Er:fiber system delivering 44 fs pulses with greater than 100 kW peak power directly at the output of standard single-mode polarization-maintaining fiber.
The pulse shape is independent of pulse pattern to a high degree, as evidenced by the robustness of subsequent broadening in short HNLFs with both normal and anomalous dispersion.
We demonstrate that this system can serve as a robust and flexible front end for seeding the two most common ultrafast laser architectures based on Yb and Ti:Sapphire, by producing high-contrast pulse trains at 1030 nm and 780 nm, respectively.
Here we implement the scheme on a system with a maximum repetition rate of up to 61 MHz, but the fundamental principles and critical hardware components are compatible with GHz repetition rates and beyond.

The present implementation, constructed entirely from polarization-maintaining (PM) fiber components, is shown in Figure \ref{fig:diagram}a).
Pulses from an Er:fiber oscillator are spectrally filtered (BPF) and routed to one of two parallel fiber paths via an electro-optic modulator (EOM) consisting of a Mach-Zender interferometer with two outputs.
One of the fibers is twisted 90 degrees and then both paths are combined via a polarization combiner (PC), such that pulses are routed onto either the fast or slow axis of the PM fibers of the rest of the system via the EOM.
The EOM is driven by a programmable RF pulse train (red) simply derived from a harmonic of the oscillator repetition rate as shown, which ensures synchronization between ultrashort optical pulses and the RF phase arriving at the EOM.
The EDFA consists of 1.5 m of Er-doped polarization-maintaining fiber (nLight ER80-4/125-HD-PM) and is pumped from both ends by a total of 4 pump diodes with up to 700 mW each.
The EDFA output is spliced to 0.85 m of polarization-maintaining anomalous-dispersion fiber (Corning PM-1550), the length of which is optimized to achieve the shortest pulse duration at the fiber output.
For 1.6 mW of seed power, we observe 405 mW at the output with a spectrum spanning $\sim1500-1600$ nm, similar to previous results \cite{Ycas_Thesis2013,Timmers_Optica2018,Hettel_OptExp2024}.

Figure \ref{fig:diagram}b) shows the output pulse shape retrieved via second harmonic frequency-resolved optical gating (SHG-FROG) for pulses from the slow axis of the PM-1550 fiber (position \textcircled{1} in figure \ref{fig:diagram}a), for different values of the duty cycle along the slow axis.
Remarkably, the pulse shape is nearly independent of the output duty cycle, even at repetition rates as low as $f_{\text{rep}}/10,000 = 6 \text{ kHz}$, which is near the detection limit of our SHG-FROG setup. 
The peak power of the output pulses exceeds 100 kW.
By writing the pulse pattern into the polarization state and sending all of the pulses through the nonlinear EDFA, the per-pulse EDFA gain remains constant resulting in compressed high-energy pulses along the desired polarization axis, and the key result of figure \ref{fig:diagram}b) shows this scheme remains robust even at a .01\% duty cycle.

Figure \ref{fig:diagram}c) further shows pulse trains measured with a fast photodiode for different pulse patterns, measured at position \textcircled{1} in figure \ref{fig:diagram}a), showing the capability for arbitrary pulse patterning with uniform pulse amplitude independent of pattern. 
We achieve 15 dB pulse contrast at 1560 nm, which we believe to be mostly a technical limit of the current implementation due to imperfect splices and fiber connector alignments, and also due to the limitations of the EOM.
At low gain, we observe a slightly better contrast of 17 dB, indicating that the EDFA gain and nonlinear propagation in the system can degrade the contrast slightly. % Can we say in one sentence what this 2 dB is due to? 
As we show later in this letter, the contrast is substantially improved after subsequent nonlinear optical processes that broadcast the comb to different spectral regions.

\begin{figure}[t]
  \centering
  \includegraphics[width=0.9\linewidth]{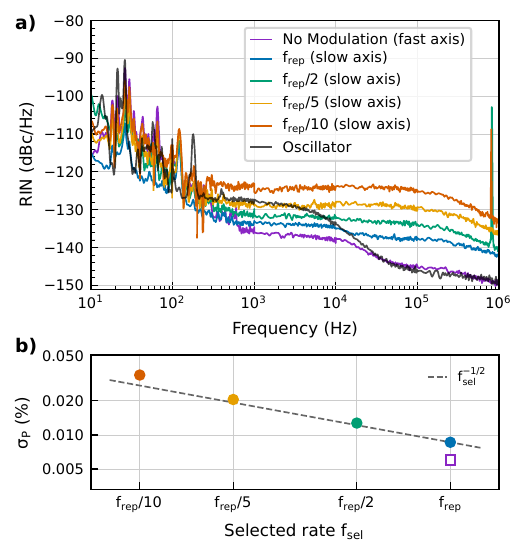}
  \caption{\fontsize{8}{10}\selectfont
  % (a) RIN from the selected pulses with various repetition rates, measured at position \textcircled{1}.
  (a) RIN of the polarization-modulated EDFA, measured at position \textcircled{1}, compared to the oscillator (black).
  The purple trace shows the RIN from the rejected fast-axis pulses with no EOM modulations.
  The blue, green, yellow, and orange curves show the RIN from the selected slow-axis pulses as the duty cycle decreases. 
  (b) Integrated RIN (1 Hz-500 kHz) vs. repetition rate.
  The dashed grey line corresponds to $1/\sqrt{f_{\text{sel}}}$ scaling, as would be expected for uncorrelated pulse-to-pulse fluctuations.
  }
  \label{fig:RIN}
\end{figure}

Many of the applications of nonlinear Er:fiber amplifiers, especially in the realm of frequency combs, require low noise.
Thus a critical question is what noise, if any, is added to the system due either to technical noise, or subsequent dynamics of the modulated pulse train.
In figure \ref{fig:RIN}a), we report the relative intensity noise (RIN) for different modulation patterns (Fig. \ref{fig:RIN}).
The detector background and the contribution from the small breakthrough pulses, scaled to the chosen repetition rate, are subtracted from the data. 
The RIN with the EOM off and all pulses along the fast axis (purple curve) is essentially identical to that of the seed oscillator (black curve) at high frequencies.
At low frequencies, the RIN is suppressed below the oscillator value due to the low-pass filtering effect of the EDFA \cite{gierschke2019RelativeAmplitudeNoise}.
Engaging the EOM, but still with 100\% duty cycle such that all pulses are along the slow axis of the fiber, the high-frequency RIN increases by approximately 7.5 dB (blue curve) due to technical noise of the driving electronics.
As the repetition rate is decreased, the RIN increases further.
However, this is expected since there are simply fewer pulses in the train. 
% If an individual pulse has energy fluctuations with variance $\sigma_E^2$,  the white noise floor of $N$ uncorrelated pulses is $\sigma_{E_N}^2=\sigma_E^2/N$. 
% Written in terms of the selected repetition rate $f_{sel}$, $\sigma_{E_N}^2=\frac{\sigma_E^2}{f_{sel}T}$ for time period $T$.
If individual pulse energies fluctuate independently with relative variance $\epsilon^2=\sigma_E^2/\langle E\rangle^2$, the one-sided white RIN floor is $\text{RIN}=2\epsilon^2/f_{sel}$ for $f \ll f_{sel}$, where $f_{sel}=f_{rep}/N$.
The relative optical power fluctuations integrated over a fixed band B, $\sigma_{\text{P}}=\sqrt{\int_B df\; \text{RIN}}$, should then scale as $1/\sqrt{f_{\text{sel}}}$. 
Figure \ref{fig:RIN}b) shows $\sigma_{\text{P}}$ vs. $f_{\text{sel}}$, compared to this ideal scaling, anchored at $f_{rep}$.
The data is mostly consistent with this ideal white noise addition result; at $f_{\text{rep}}/10$, with slightly higher excess noise over the ideal result observed at lower duty cycles.

\begin{figure}[h]
  \centering
  \includegraphics[width=0.8\linewidth]{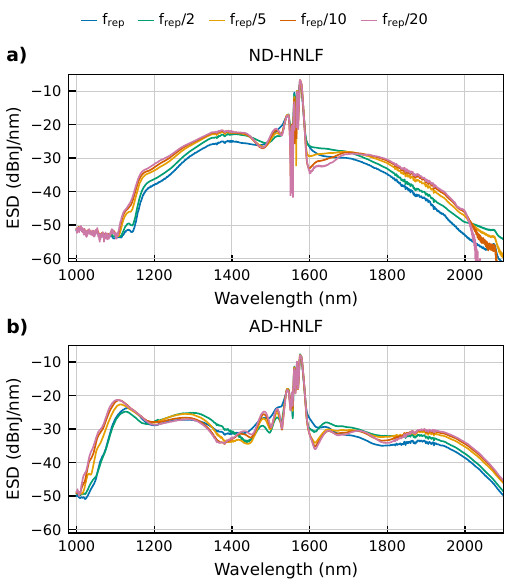}
  \caption{\fontsize{8}{10}\selectfont
  Optical spectra of the selected pulses from the (a) normal dispersion and (b) anomalous dispersion HNLFs normalized to the chosen repetition rate also proves to be nearly independent of the duty cycle.} 
  \label{fig:pulses+spectra}
\end{figure}

A critical test of the robustness of this polarization modulation scheme is the applicability of the output pulses to supercontinuum generation in HNLF.
While deterministic, supercontinuum spectra are extremely sensitive to subtle changes in input pulse energy or pulse shape.
Figures \ref{fig:pulses+spectra}a) and \ref{fig:pulses+spectra}b), obtained from \textcircled{2} in Fig. \ref{fig:diagram}a), show the results of spectral broadening in both normal- (ND) and anomalous-dispersion (AD) HNLFs.
The elliptical-core PM ND-HNLF and AD-HNLF obtained from OFS specialty photonics have 4 $\upmu$m mode field diameter, dispersion of $-0.8$ and $+1.0$~ps/(nm\,km) at 1550 nm, and fiber lengths of 4 cm and 7 cm, respectively.
Only the pulse pattern was changed between acquisitions of the data in Fig. \ref{fig:pulses+spectra}, and the EDFA pump diode currents were left fixed.
For these results, the slow axis of the PM1550 fiber is spliced to the HNLF fast axis, and the output power is normalized to $f_{\text{sel}}$ such that the per-pulse energy spectral density (ESD) in dBnJ/nm is shown.
The spectra at different duty cycles are nearly the same, but small changes are observable.
Slightly higher ESD and broader bandwidth are observed for lower duty cycle patterns.
We attribute this to back reflections of slow-axis pulses from the splice to the HNLF, which steals gain from the EDFA, slightly lowering the average pulse energy launched into the HNLF.
This could be improved in future implementations using a tapered splice to achieve better mode matching between the PM1550 fiber and the HNLF.
The broadened spectrum obtained from the normal-dispersion HNLF supports a transform-limited pulse duration of $12.7$ fs, and can be compressed in relatively straightforward fashion using glass wedges and chirped mirrors \cite{Timmers_Optica2018,Lesko_NatPhot2021}.
The AD-HNLF output spectrum nearly spans an octave and exhibits the typical Raman-shifted soliton + dispersive wave (DW) structure \cite{brida_ultrabroadband_2014}.

\begin{figure}[h]
  \centering
  \includegraphics[width=0.8\linewidth]{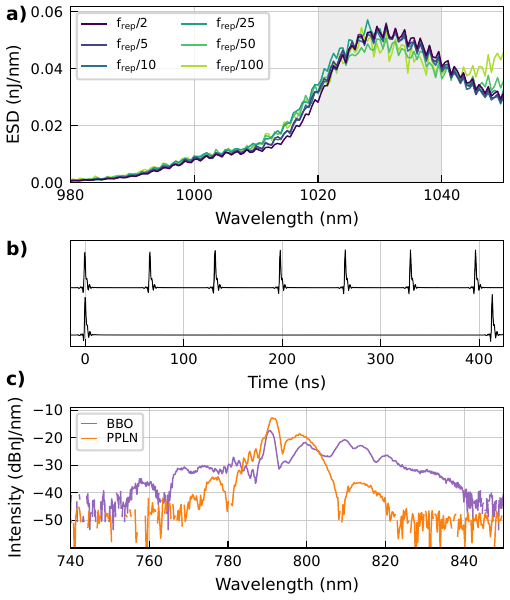}
  \caption{\fontsize{8}{10}\selectfont
  % Characterization of the 1030 nm dispersive wave (DW) from the AD-HNLF for seeding Yb:fiber amplifiers.
  The 1030 nm dispersive wave (DW) from the AD-HNLF can be used for seeding Yb:fiber amplifier while the 790 nm second harmonic of the arbitrarily patterned 44 fs pulses enables seeding Ti:Sapphire systems.  
  (a) Optical spectra from the DW normalized to the selected repetition rate. 
  (b) Example pulse sequences obtained from the 1020-1040 nm band (gray region in (a)).
  The nonlinearities help to improve the pulse contrast better than the noise floor of the measurement, >30 dB.
  (c) Optical spectra from the second harmonic of the EDFA output.
  }
  \label{fig:1030nm}
\end{figure}

The DW at 1 $\upmu$m can be used for seeding Yb:fiber systems with arbitrarily programmed pulse patterns.
Figure \ref{fig:1030nm}a) shows DW spectra at several repetition rates after optimizing the EDFA pump diode currents to optimize the power at 1030 nm. 
The pulse energy is $0.5$ nJ within the 1025-1035 nm band.
Achieving these overlapping spectra at 1 $\upmu$m requires fine tuning of the EOM DC offset bias separately for each RF duty cycle to account for changes in the incident RF power and heating of the EOM.
To characterize the pulse contrast and RIN of the DW, we isolate a portion of the spectrum between 1020-1040 nm, the gray region of figure \ref{fig:1030nm}a), using a diffraction grating, and analyze this light separately.
Figure \ref{fig:1030nm}b) shows the pulse patterns measured with a high-speed photodiode and a 12-bit oscilloscope.
No rejected pulses are observed, indicating a pulse contrast greater than 30 dB, which is the limit of our detection setup.
% We attribute the additional contrast at 1030 nm to the poor DW generation of uncompressed fast-axis pulses. 
% While this is true, this isn't actually what happened in the lab..., in fact, I saw *more* broadening along the fast axis, than the slow axis... and we attributed this to more reflections, which is why we mention tapered splicing in the text.
% So, while it is true in theory, in practice, you're limited by how much of the pulse can you actually stuff into the fiber...
% hopefully we can just avoid this "can of worms"... - Z.W. 
In general, we find the RIN of the DW wave to be the parameter most sensitive to the EOM drive parameters, indicating this is perhaps the best parameter to optimize on.
After optimization, for $f_{\text{sel}} = f_{\text{rep}}/4$, we measure a RIN for the DW of approximately $-90$ dBc/Hz for frequencies greater than 1 MHz, which is 20 dB larger than the RIN with $f_{\text{sel}} = f_{\text{rep}}$ and the EOM disengaged, corresponding to 15 dB of added RIN over the ideal case due to the modulation scheme.
This is due to multiplication of the excess noise at 1550 nm shown in figure \ref{fig:RIN} in the highly nonlinear broadening process.
The integrated RIN for $f_{\text{sel}} = f_{\text{rep}}/4$ for the DW yields $\sigma_{\text{rel}} = 8.3\%$, compared to $1.7\%$ in the ideal (EOM-disengaged) case.

We separately demonstrate the ability to use this setup to seed Ti:Sapphire lasers by generating the second harmonic (SHG) of the arbitrarily patterned 44 fs pulses at 780 nm. 
Figure \ref{fig:1030nm}c) shows the optical spectra after SHG in beta-BaB$_2$O$_4$ (BBO) and periodically-poled lithium niobate (PPLN) crystals, with 0.17 nJ and 0.24 nJ pulse energies, respectively.
We observe greater than 24 dB contrast for the SHG light, which is comparable to that achieved for Pockels cell and Acousto-optic based devices routinely used for pulse picking of Ti:Sapphire oscillators \cite{Floess_OptExp2022}.
% Shoud cite some stuff here. Maybe some commercial websites? Maybe some technical pubs from CLEO, SPIE, etc.?
% Here is some stuff I find online (more searching to do):
%
% Pockels Cell:
%
% https://gwu-lasertechnik.de/ultrafast-pulse-selector/
%
% AOM:
% https://www.phototechnica.co.jp/wp-content/uploads/2015/03/pulseSelect-Pulse-Picker-Single-and-Dual_2019_ph_web-.pdf

In conclusion, we have demonstrated a flexible pulse-picking scheme for nonlinear amplifiers by encoding the pulse patterning into the polarization state of the pulses seeding the amplifier, thereby nominally maintaining the same amplified pulse energy and preserving the output pulse shape independent of the selected pattern.
We have evaluated the performance of this scheme, and the basic premise of identical gain and nonlinear pulse propagation for different duty cycles, with a series of increasingly stringent tests, starting with the fundamental pulse shape and intensity noise, and ending with supercontinuum generation in highly-nonlinear fibers. 
Imperfections in the scheme become more apparent as the application becomes more sensitive to subtle differences in pulse shape or pulse energy.
However, we show that even for highly nonlinear processes, such as broadcasting an Er:fiber comb to 1 $\upmu$m, good results can be obtained with careful optimization.
As most of the limitations we encounter are technical in origin, future work can implement active feedback of the EOM drive parameters and fiber amplifier pump power to achieve improved results.
We demonstrate the utility of this scheme for producing arbitrarily seed pulse patterns for the two most commonly used high-energy ultrashort pulse laser architectures, based on Yb and Ti:Sapphire gain media.
Our current demonstration employs a fundamental oscillator repetition rate of 61 MHz, but the principles and hardware implementation can be scaled to GHz repetition rates and beyond in a straightforward manner, enabling arbitrary pulse patterning with sub-ns precision or pulses on demand with sub-ns latency.

\section*{Acknowledgements}
This work was supported by the U.S. National Science Foundation under award number 2216021 and the Air Force Office of Scientific Research under award number FA9550-201-0259.
Z.H.W. acknowledges support from the U.S. National Science Foundation Graduate Research Fellowship Program.

\section*{Disclosures}
M.J.W. Y.Q, M.S., T.K.A.: Stony Brook University (P)

\section*{Data Availability}
All data is available from the authors upon reasonable request. 

%%%%%%%%%%%%%%%%%%%%%%% References %%%%%%%%%%%%%%%%%%%%%%%%%

%%%%%%%%%% If using BibTeX:
\bibliography{tunable_seed}
% Full bibliography added automatically for Optics Letters submissions; the following line will simply be ignored if submitting to other journals.
% Note that this extra page will not count against page length
\bibliographyfullrefs{tunable_seed}

% Please include bios and photos of all authors for aop articles
% \ifthenelse{\equal{\journalref}{aop}}{%
% \section*{Author Biographies}
% \begingroup
% \setlength\intextsep{0pt}
% \begin{minipage}[t][6.3cm][t]{1.0\textwidth} % Adjust height [6.3cm] as required for separation of bio photos.
%   \begin{wrapfigure}{L}{0.25\textwidth}
%     \includegraphics[width=0.25\textwidth]{john_smith.eps}
%   \end{wrapfigure}
%   \noindent
%   {\bfseries John Smith} received his BSc (Mathematics) in 2000 from The University of Maryland. His research interests include lasers and optics.
% \end{minipage}
% \begin{minipage}{1.0\textwidth}
%   \begin{wrapfigure}{L}{0.25\textwidth}
%     \includegraphics[width=0.25\textwidth]{alice_smith.eps}
%   \end{wrapfigure}
%   \noindent
%   {\bfseries Alice Smith} also received her BSc (Mathematics) in 2000 from The University of Maryland. Her research interests also include lasers and optics.
% \end{minipage}
% \endgroup
% }{}

\end{document}